%% file: pianopoet.tex
\documentclass{article}
\usepackage[T1,OT1]{fontenc}
\usepackage{iclr2027_conference,times}

\providecommand{\arxivbuild}{1}
\newcommand{\iclrspace}[1]{\ifnum\arxivbuild=0\relax\vspace{#1}\fi}

\input{math_commands.tex}

\usepackage{hyperref}
\hypersetup{
    colorlinks=true,
    linkcolor=[rgb]{0,0,0.5},
    filecolor=[rgb]{0,0,0.5},
    urlcolor=[rgb]{0,0,0.5},
    citecolor=[rgb]{0,0,0.5}
}
\usepackage{url}
\usepackage{array}
\usepackage{booktabs}
\usepackage{siunitx}
\usepackage{pifont}
\usepackage{makecell}
\usepackage{adjustbox}
\usepackage{tablefootnote}
\usepackage{graphicx}
\usepackage{subcaption}

\usepackage{wrapfig}
\usepackage{multirow}

\usepackage[table]{xcolor}
\usepackage[capitalise,noabbrev,nameinlink,nosort]{cleveref}
    \definecolor{shallowblue}{RGB}{225,238,250}

\definecolor{shallowblue}{RGB}{225,238,250}
\newcommand{\cmark}{\ding{51}}
\newcommand{\xmark}{\ding{55}}

\title{PianoPoet: Unifying Piano Transcription and Rendering via Autoregressive Modeling}

\author{%
\makebox[\dimexpr\textwidth-2\tabcolsep\relax][c]{%
\begin{tabular}[t]{@{}c@{}}
Louis Bradshaw$^{1,2}$\thanks{Equal contribution.}%
\enspace\thanks{Work done during an internship at Sony Group Corporation.} \quad
Zhi Zhong$^{1}$\footnotemark[1]
\quad Shuyang Cui$^{1}$\\
Keisuke Toyama$^{1}$ \quad Kin Wai Cheuk$^{1}$ \quad Christian Simon$^{1}$ \quad Seungheon Doh$^{1}$\\
Qiyu Wu$^{1}$ \quad Wei-Hsiang Liao$^{1}$ \quad Shusuke Takahashi$^{1}$ \quad
Yuki Mitsufuji$^{1}$\\[0.6em]
\normalfont $^{1}$Sony Group Corporation \quad
\normalfont $^{2}$Queen Mary University of London\\
\normalfont\href{mailto:zhi.zhong@sony.com}{\texttt{zhi.zhong@sony.com}}
\end{tabular}%
}%
}

\iclrfinalcopy
\makeatletter
\ifnum\arxivbuild=1\relax
    \renewcommand{\section}{\@startsection{section}{1}{\z@}
        {-1.25ex plus -0.5ex minus 0.2ex}{0.70ex plus 0.3ex minus 0.2ex}
        {\large\sc\raggedright}}
    \renewcommand{\subsection}{\@startsection{subsection}{2}{\z@}
        {-0.95ex plus -0.5ex minus 0.2ex}{0.45ex plus 0.2ex}
        {\normalsize\sc\raggedright}}
\fi
\makeatother
\begin{document}

\maketitle
\ifnum\arxivbuild=1\relax
    \fancyhead{}
    \renewcommand{\headrulewidth}{0pt}
    \raggedbottom
\fi

\begin{abstract}
\input{sections/0_abstract}
\end{abstract}

\section{Introduction}
\label{sec:intro}
\input{sections/1_intro}

\section{Related Work}
\label{sec:related_wors}
\begin{wrapfigure}{R}{0.46\linewidth}
    \centering
    \includegraphics[width=\linewidth]{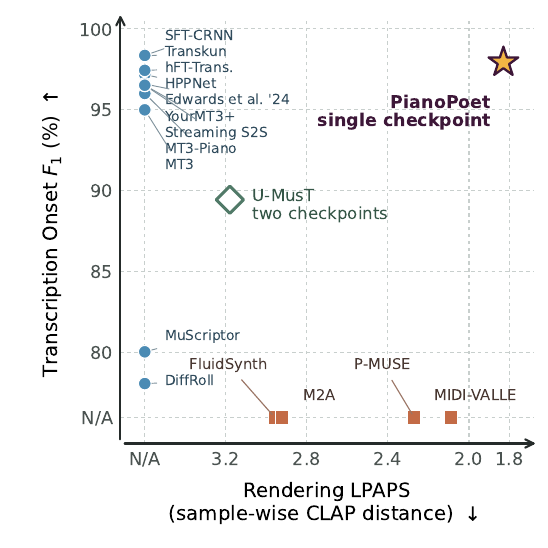}
    \caption{Piano transcription and rendering on the MAESTRO test set.
    N/A is used for single-task models.
    With a single checkpoint, PianoPoet achieves the lowest LPAPS among the
    methods shown and is competitive in onset $F_1$ score.}
    \label{fig:joint-capability}
\end{wrapfigure}

\textbf{Piano transcription.} Historically, piano transcription has been modeled as a discriminative problem, involving frame-wise prediction of pitch activations~\citep{hawthorne2017onset-and-frame, kong2021pianotranscription, wei2022hppnet, toyama2023hft, wang2025mft-film}.
Extending this framework, \citet{yan2021semicrf} models note onset and offset times with Conditional Random Fields (CRFs)
and achieve SOTA performance in follow-up work \citep{yan2024transkun}. Recently, \citet{wei2026sft-crnn} reformulate the task as a distribution-matching problem which can be approached with an optimal transport objective.

While diffusion-based methods have been explored \citep{kinwai2023diffroll, yeung2026noise2note},
language modeling (LM) approaches have been more popular for generative transcription models. Among these, \citet{hawthorne2021mt3piano} introduce a T5-like \citep{raffel2020T5} encoder-decoder LM for piano transcription, which is extended to multiple instruments in subsequent work \citep{gardner2021mt3, kinwai2024mrmt3, chang2024yourmt3+}. \citet{wei2025streaming-seq2seq} utilize an AR transformer to achieve streaming piano transcription.
More recently, MuScriptor \citep{rouard2026muscriptor} presents a decoder-only AR-LM with 1.4B parameters trained on large-scale data.

\textbf{Neural audio codecs.} Audio language modeling has shown competitive performance in generative audio tasks~\citep{kreuk2022audiogen, sheffer2023im2wav, comunita2024specmaskgit, yang2024visualechoes, wang2024maskgct, ye2025Xcodec2, viertola2025vaura, zhong2025specmaskfoley, caillon2026magentart, nagashima2026studiesfor, nagashima2026passing}.
Neural audio codecs~\citep{defossez2022encodec, kumar2023dac} are encoder-decoder models that compress audio signals into discrete audio tokens, a compact representation which enables language-modeling approaches to audio generation.
Vector quantization (VQ)~\citep{oord2017vqvae} is often employed residually (RVQ) to extend the codebook size of neural audio codecs~\citep{defossez2022encodec, kumar2023dac, li2025spectrostream}.
Scalar quantization methods, e.g., LFQ and FSQ \citep{yu2024magvit2, mentzer2023fsq}, have enabled the vocabulary size of audio codecs to scale to around 16 bits~\citep{parker2025stablecodec, ye2025Xcodec2}. Infinity~\citep{han2025infinity} further extends the vocabulary size to 64 bits in computer vision.

\textbf{Piano rendering.} The naive concatenation of separate piano note samples can sound mechanical. \citet{dong2022deepperformer} pioneered full-track neural MIDI rendering for piano,
and M2A \citep{tang2025m2a} improves this methodology; however, both methods suffer from missing acoustic details.
MIDI-VALLE~\citep{tang2025midivalle} adapts an LM-based text-to-speech (TTS) approach~\citep{chen2025valle} for piano rendering:
audio signals are tokenized using a version of the EnCodec \citep{defossez2022encodec} neural audio codec finetuned for piano acoustics. To predict tokens for the multiple residual codebooks, the authors combine an autoregressive LM and a bidirectional LM.
Recently, P-MUSE \citep{jing2026pmuse} adapts a diffusion-based TTS method \citep{eskimez2024e2tts} to MIDI-to-audio rendering.

\textbf{Unified piano models.} \citet{hawthorne2018Wave2Midi2Wave} introduce the MAESTRO dataset and train neural models on it for piano transcription and rendering with different architectures \citep{hawthorne2017onset-and-frame, van2016wavenet}.
U-MusT \citep{jung2025umust} revisits this topic, using the T5 architecture~\citep{raffel2020T5} to approach the general music-score-to-audio task with piano rendering as a sub-task, and the audio-to-music-score task with piano transcription as a sub-task. Although both directions use a unified architecture, U-MusT approaches piano transcription and rendering with two separate checkpoints.
\iclrspace{-2mm}
\section{Methodology}
\label{sec:method_pianopoet}
\iclrspace{-2mm}
\input{sections/3_0_method}
\iclrspace{-1mm}
\subsection{Semantic Audio Frames for Transcription}
\label{ssec:method_pianopoet_trans}
\iclrspace{-1mm}
\input{sections/3_1_method}
\iclrspace{-1mm}
\subsection{Acoustic Tokenization with a 64-bit Binary Quantizer}
\label{ssec:piano-dac}
\begin{wrapfigure}{r}{0.45\linewidth}
    \centering
    \includegraphics[width=\linewidth]{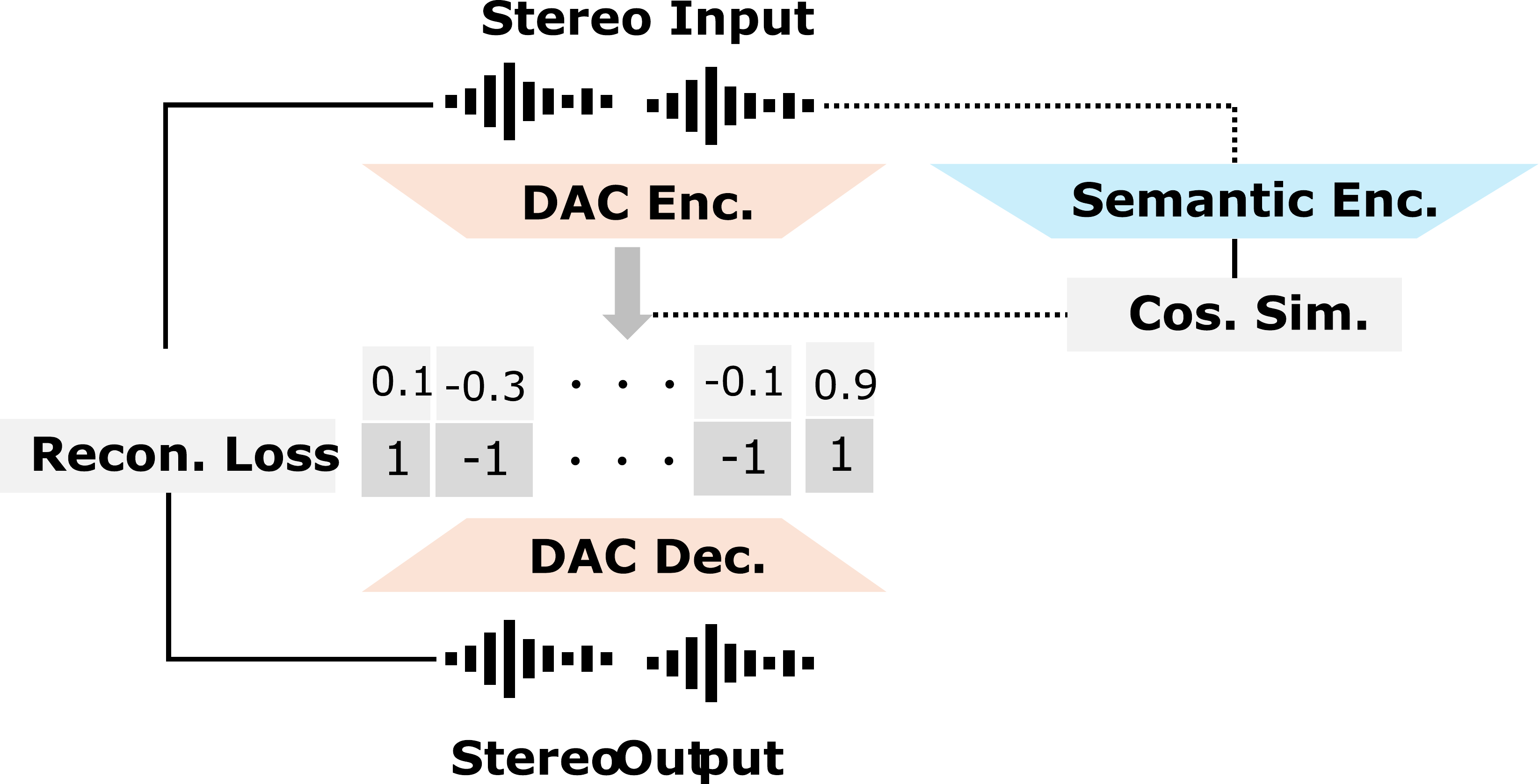}
    \caption{PianoPoet DAC and its training losses. We add the semantic distillation loss after one million training steps.}
    \label{fig:codec}
\end{wrapfigure}

\iclrspace{-1mm}
Neural audio codecs decide the upper bound of piano rendering performance.
However, existing codecs work poorly for real piano performances (\cref{ssec:ablation_codec}).
To address this, we train our own codec, \textit{PianoPoet DAC} (\cref{fig:codec}), based on the DAC architecture \citep{kumar2023dac}. Here, we briefly overview our design.

\textbf{Codec architecture.} We set the input and output channels to 2 to support stereo.
We use a sample rate of 48 kHz and set the down-sampling rate to 960, resulting in a latent rate of 50 Hz.
\textbf{Quantization bottleneck.} We replace the original RVQ bottleneck with a binary (1-bit) quantizer, eliminating the need for codebook commitment losses. We implement this using FSQ with a per-dimension level of 2 \citep{mentzer2023fsq}.
We represent each audio token with 64 bits, i.e., a codebook vocabulary size of $2^{64}$. This results in a final constant bit-rate 50 frames/s $\times$ 64 bits $=$ 3.2 kbps.
\textbf{Reconstruction loss.} In addition to the mel-reconstruction losses, we include a mid-side \citep{parker2026samevae} mel loss for stable stereo training.
\textbf{Semantic post-training.} Injecting features from speech recognition into neural audio codecs can be beneficial to downstream generative models built using their representation space \citep{zhang2024speechtokenizer, defossez2024moshi, parker2025stablecodec}. In codec post-training, we adapt this approach by applying a cosine similarity loss between the pre-quantization embeddings and features from the semantic encoder trained for piano transcription.
\iclrspace{-1mm}
\subsection{Predicting Acoustic Tokens for Piano Rendering}
\label{ssec:method_pianopoet_render}
\iclrspace{-1mm}
\begin{wraptable}{r}{0.45\linewidth}
  \centering
  \iclrspace{-4mm}
  \caption{Model size of parallel linear heads under different codebook factorization.}
  \label{tab:codebook-factorization}
  \small
  \setlength{\tabcolsep}{4pt}
  \begin{tabular*}{\linewidth}{@{}l@{\extracolsep{\fill}}ccc@{}}
    \toprule
    & \textbf{8$\boldsymbol{\times}$8-bit (ours)}
    & 4$\times$16-bit
    & 2$\times$32-bit \\
    \midrule
    Params. & \textbf{1.6M} & 201M & 6597B \\
    \bottomrule
  \end{tabular*}
\end{wraptable}

A single prediction head over the 64-bit codebook would require $2^{64}$
outputs. Following \citet{yu2024magvit2}, we factorize the codebook into eight
8-bit subspaces and predict one of $2^8$ values for each subspace. In the
rendering ablation (\cref{ssec:ablation_rendering}), we evaluate a parallel
variant that uses eight linear heads to predict the subspaces independently
within each audio frame. For this variant, the eight-way factorization requires
1.6M prediction-head parameters, compared with 201M for four 16-bit subspaces
(\cref{tab:codebook-factorization}).

In our final model, following recent work on audio modeling with RVQ codecs
\citep{yang2023uniaudio,defossez2024moshi,caillon2026magentart}, we use a
small, single-layer depth transformer that decodes the final hidden state into
eight sequential autoregressive predictions in each audio frame. In both linear
and transformer head cases, we construct input token embeddings for each audio
frame by using separate embedding layers for each 8-bit subspace and averaging
the resulting embeddings. We average the cross-entropy losses over the eight
subspace predictions within each audio frame.

When constructing training sequences for piano rendering, we include an
acoustic prompt which is prepended to the prompt MIDI tokens in 90\% of
training examples. This consists of a random five-second chunk taken from the
same audio file. At inference time, we can use this to control various acoustic
aspects of the renderings, such as stereo position, which we explore in
\cref{ssec:res_qualitative}.

\iclrspace{-3mm}
\section{Experiments}
\label{sec:exp}
\iclrspace{-3mm}
We first benchmark PianoPoet against prior task-specific models for piano transcription and rendering. We then use single-task variants of PianoPoet to evaluate design choices for each task. For transcription, we compare audio input representations
(\cref{ssec:method_pianopoet_trans}).
For rendering, we compare acoustic token prediction heads
(\cref{ssec:method_pianopoet_render}) and test the effect of semantic
distillation (\cref{ssec:piano-dac}). We then use these results to configure
PianoPoet and compare it with the single-task models on both tasks. We also
benchmark PianoPoet DAC against existing piano-specific and general-purpose
neural audio codecs. Finally, we test whether acoustic prompts control the
stereo position of rendered audio.

\iclrspace{-1mm}
\subsection{Datasets}
\label{ssec:exp_data}
\iclrspace{-1mm}
\input{sections/4_1_datasets}
\iclrspace{-1mm}
\subsection{Experimental Setup}
\label{ssec:exp_setup}
\iclrspace{-1mm}
\input{sections/4_2_setup}

\input{sections/4_3_inference_and_metrics}
\iclrspace{-2mm}
\section{Results}
\label{sec:results}
\iclrspace{-2mm}

\input{sections/5_0_comparison}

\begin{table}[t]
    \centering
    \caption{Benchmark of piano transcription methods on the MAESTRO v3 and
    MAPS test sets. PianoPoet's MAPS scores are obtained without finetuning on
    the MAPS training set. Baseline scores come from the original papers,
    except for MuScriptor, which we evaluate ourselves. Best scores per column
    within each method category are bold. Dashes mark missing entries.}
    \label{tab:piano_transcription_benchmark}

    \scriptsize
    \setlength{\tabcolsep}{2pt}

    \resizebox{0.9\columnwidth}{!}{%
    \begin{tabular}{l*{6}{c}}
        \toprule
        \textbf{Model}
        & \multicolumn{3}{c}{\textbf{MAESTRO v3} \%}
        & \multicolumn{3}{c}{\textbf{MAPS} \%} \\
        \cmidrule(lr){2-4}
        \cmidrule(lr){5-7}

        & \makecell{\textbf{Onset}\\\textbf{F1}$\uparrow$}
        & \makecell{\textbf{Onset \&}\\\textbf{offset F1}$\uparrow$}
        & \makecell{\textbf{Onset, offset}\\
                    \textbf{\& velocity F1}$\uparrow$}
        & \makecell{\textbf{Onset}\\\textbf{F1}$\uparrow$}
        & \makecell{\textbf{Onset \&}\\\textbf{offset F1}$\uparrow$}
        & \makecell{\textbf{Onset, offset}\\
                    \textbf{\& velocity F1}$\uparrow$} \\
        \midrule

        \multicolumn{7}{@{}l}{\textit{Discriminative methods}} \\

        HPPNet~\citep{wei2022hppnet}
        & 97.18 & 83.80 & 82.24 & 86.63 & 64.39 & \textbf{59.77} \\

        hFT-Transformer~\citep{toyama2023hft}
        & 97.44 & 90.53 & 89.48 & 85.14 & \textbf{66.34} & 48.20 \\

        \citet{edwards2024robust-piano-amt}
        & 96.60 & -- & -- & 88.40 & -- & -- \\

        Transkun~\citep{yan2024transkun}
        & 98.32 & \textbf{93.48} & \textbf{92.94}
        & \textbf{90.38} & -- & -- \\

        SFT-CRNN~\citep{wei2026sft-crnn}
        & \textbf{98.36} & 90.78 & -- & -- & -- & -- \\

        \midrule
        \multicolumn{7}{@{}l}{\textit{Generative methods}} \\

        MT3-Piano~\citep{hawthorne2021mt3piano}
        & 96.01 & 83.94 & 82.75 & -- & -- & -- \\

        MT3~\citep{gardner2021mt3}
        & 95.00 & 80.00 & -- & -- & -- & -- \\

        DiffRoll~\citep{kinwai2023diffroll}
        & 78.10 & -- & -- & -- & -- & -- \\

        YourMT3+~\citep{chang2024yourmt3+}
        & 96.52 & -- & -- & 86.25 & -- & -- \\

        Streaming Seq2Seq~\citep{wei2025streaming-seq2seq}
        & 96.52 & 89.44 & -- & -- & -- & -- \\

        U-MusT A2I~\citep{jung2025umust}
        & 89.45 & -- & -- & -- & -- & -- \\

        MuScriptor-1.4B~\citep{rouard2026muscriptor}
        & 80.06 & 35.69 & -- & 86.15 & 46.24 & -- \\

        \rowcolor{shallowblue}
        PianoPoet (ours, unified)
        & \textbf{97.94}
        & \textbf{91.50}
        & \textbf{90.62}
        & \textbf{89.70}
        & \textbf{67.11}
        & \textbf{53.65} \\

        \bottomrule
    \end{tabular}%
    }

\end{table}

\begin{table}[t]
    \centering
    \caption{Benchmark of piano rendering methods on the MAESTRO v3 test set.
    See \cref{ssec:metrics} for metric definitions. For note-level $F_1$ scores,
    we transcribe the rendered audio using the default checkpoint from the
    Transkun GitHub repository. The Transkun scores in
    \cref{tab:piano_transcription_benchmark} are taken from
    \citet{yan2024transkun}, who evaluated a different checkpoint.
    For pedal distance, we estimate pedal depth following
    \citet{zhang2026pedal}. Best scores are bold. Dashes mark missing entries.}
    \label{tab:rendering_main}
    \footnotesize
    \setlength{\tabcolsep}{1pt}
    \renewcommand{\arraystretch}{1.05}

    \resizebox{\columnwidth}{!}{%
    \begin{tabular}{
        @{}l
        *{14}{c}
        @{}
    }
        \toprule
        \textbf{Renderer}
        & \multicolumn{3}{c}{\textbf{FD}$\downarrow$}
        & \multicolumn{3}{c}{\textbf{MMD}$\downarrow$}
        & \textbf{LPAPS}$\downarrow$
        & \multicolumn{3}{c}{\textbf{Note-level F1 \%}$\uparrow$}
        & \textbf{Pedal}$\downarrow$
        & {\makecell{\textbf{Log-RMS}\\\textbf{Corr.}}$\uparrow$}
        & \textbf{Mel}$\downarrow$
        & {\makecell{\textbf{Subj.}\\\textbf{Quality} $\uparrow$}} \\
        \cmidrule(lr){2-4}
        \cmidrule(lr){5-7}
        \cmidrule(lr){8-8}
        \cmidrule(lr){9-11}
        \cmidrule(lr){12-12}
        \cmidrule(lr){13-13}
        \cmidrule(lr){14-14}
        \cmidrule(l){15-15}
        {}
        & {\textbf{MERT}} & {\textbf{PaSST}} & {\textbf{CLAP}}
        & {\textbf{MERT}} & {\textbf{PaSST}} & {\textbf{CLAP}}
        & {\textbf{CLAP}}
        & {\textbf{Onset}}
        & {\makecell{\textbf{Onset,}\\\textbf{Offset}}}
        & {\makecell{\textbf{Onset, Offset}\\\textbf{\& Velocity}}}
        & {} & {} & {} & {} \\
        \midrule

        Real recording
        & 0.00 & 0.00 & 0.00
        & 0.00 & 0.00 & 0.00
        & 0.0 & 98.33 & 91.72 & 91.29
        & 0.129 & 1.000 & 0.0 & 4.55 \\

        \midrule
        \multicolumn{15}{@{}l}{\textit{Non-neural-network}} \\

        FluidSynth\tablefootnote{\href{https://www.fluidsynth.org/}{www.fluidsynth.org, FluidR3\_GM.sf2 ver.3.1 was used.}}
        & 5.13 & 364 & 0.843
        & 28.1 & 149 & 7.10
        & 2.94 & \textbf{98.71} & \textbf{90.28} & \textbf{65.29}
        & \textbf{0.182} & 0.836 & 2.15 & 1.73 \\

        \midrule
        \multicolumn{15}{@{}l}{\textit{Without audio prompt}} \\

        \mbox{M2A~\citep{tang2025m2a}}
        & 1.29 & 150 & 0.464
        & 5.43 & 75.4 & 3.56
        & 2.94 & 17.61 & 6.44 & 5.00
        & 0.258 & 0.771 & 1.73 & -- \\

        \mbox{U-MusT I2A~\citep{jung2025umust}}
        & 0.557 & 120 & 0.141
        & 2.04 & 55.7 & 0.734
        & 3.18 & 6.21 & 2.31 & 1.37
        & 0.308 & 0.0941 & 2.09 & -- \\

        \midrule
        \multicolumn{15}{@{}l}{\textit{Prompted with 3~s of paired audio and MIDI}} \\

        \mbox{MIDI-VALLE~\citep{tang2025midivalle}}
        & 1.45 & 126 & 0.136
        & 7.87 & 53.8 & 0.689
        & 2.09 & 81.19 & 33.79 & 30.11
        & 0.311 & 0.829 & 1.47 & 2.59 \\

        \midrule
        \multicolumn{15}{@{}l}{\textit{Conditioned on 5~s of audio}} \\

        \mbox{P-MUSE~\citep{jing2026pmuse}}
        & 0.967 & 119 & 0.429
        & 4.84 & 48.8 & 3.36
        & 2.27 & 90.84 & 32.45 & 26.24
        & 0.381 & 0.847 & 1.42 & 2.39 \\

        \rowcolor{shallowblue}
        {PianoPoet (ours, unified)}
        & \textbf{0.136} & \textbf{64.3} & \textbf{0.0631}
        & \textbf{0.417} & \textbf{30.4} & \textbf{0.282}
        & \textbf{1.83}
        & 70.47 & 40.79 & 36.63
        & 0.201 & \textbf{0.957} & \textbf{1.12} & \textbf{4.15} \\
        \bottomrule
    \end{tabular}%
    }
\end{table}

\subsection{Transcription ablation}
\label{ssec:ablation_transcribe}

\begin{table}[t]
    \centering
    \caption{Piano transcription ablations, evaluated on the MAESTRO v3 and MAPS test
    sets. Aug.\ denotes waveform augmentation. Best scores are bold. Dashes mark missing entries.}
    \label{tab:input_feature_ablation}

    \scriptsize
    \setlength{\tabcolsep}{2pt}

    \resizebox{0.9\columnwidth}{!}{%
    \begin{tabular}{
        >{\raggedright\arraybackslash}p{3.5cm}
        cc
        *{6}{c}
    }
        \toprule
        \textbf{Model}
        & \textbf{Aug.}
        & \textbf{Synth.}
        & \multicolumn{3}{c}{\textbf{MAESTRO v3} \%}
        & \multicolumn{3}{c}{\textbf{MAPS} \%} \\
        \cmidrule(lr){4-6}
        \cmidrule(lr){7-9}

        & & &
        \makecell{\textbf{Onset}\\\textbf{F1}$\uparrow$}
        & \makecell{\textbf{Onset \&}\\\textbf{offset F1}$\uparrow$}
        & \makecell{\textbf{Onset, offset}\\
                    \textbf{\& velocity F1}$\uparrow$}
        & \makecell{\textbf{Onset}\\\textbf{F1}$\uparrow$}
        & \makecell{\textbf{Onset \&}\\\textbf{offset F1}$\uparrow$}
        & \makecell{\textbf{Onset, offset}\\
                    \textbf{\& velocity F1}$\uparrow$} \\
        \midrule

        \multicolumn{9}{@{}l}{%
            \textit{Generative piano transcription baseline}} \\

        Streaming Seq2Seq~\citep{wei2025streaming-seq2seq}
        & -- & --
        & 96.52 & 89.44 & --
        & -- & -- & -- \\
        \midrule

        \multicolumn{9}{@{}l}{\textit{Acoustic-token input}} \\

        Acoustic tokens
        & $\times$ & $\checkmark$
        & 79.00 & 56.00 & 53.19
        & 67.14 & 17.83 & 13.42 \\

        \quad - w/ semantic distillation
        & $\times$ & $\checkmark$
        & 75.96 & 52.60 & 49.99
        & 65.74 & 18.45 & 13.72 \\
        \midrule

        \multicolumn{9}{@{}l}{%
            \textit{Mel input and data ablations}} \\

        Mel
        & $\checkmark$ & $\checkmark$
        & 97.39 & 87.87 & 86.40
        & 89.66 & 67.43 & 53.30 \\

        \quad - no synthetic data
        & $\checkmark$ & $\times$
        & 95.98 & 81.15 & 78.92
        & 88.25 & 63.63 & 48.26 \\

        \quad - no data augmentation
        & $\times$ & $\checkmark$
        & 96.87 & 87.95 & 86.57
        & 84.08 & 56.83 & 43.84 \\
        \midrule

        \multicolumn{9}{@{}l}{\textit{Semantic encoder}} \\

        \rowcolor{shallowblue}
        Conformer (frozen)
        & $\checkmark$ & $\checkmark$
        & 97.99 & 91.57 & 90.69
        & 89.83 & 67.18 & 52.32 \\

        \quad - no synthetic data
        & $\checkmark$ & $\times$
        & 96.77 & 87.11 & 85.70
        & 89.23 & 65.73 & 52.91 \\

        Conformer
        & $\checkmark$ & $\checkmark$
        & \textbf{98.00}
        & \textbf{91.61}
        & \textbf{90.73}
        & \textbf{89.96}
        & \textbf{68.59}
        & \textbf{53.88} \\
        \midrule

        \multicolumn{9}{@{}l}{\textit{Unified models}} \\

        \rowcolor{shallowblue}
        PianoPoet
        & $\checkmark$ & $\checkmark$
        & 97.94 & 91.50 & 90.62
        & 89.70 & 67.11 & 53.65 \\

        \bottomrule
    \end{tabular}%
    }

\end{table}

\begin{table}[t]
    \centering
    \caption{Benchmark of neural audio codecs (metrics in \cref{ssec:metrics}).
    We apply mono codecs separately to the left and right channels. $F_s$ denotes
    the sampling rate. Best scores are bold.}
    \label{tab:codec_quality}
    \scriptsize
    \setlength{\tabcolsep}{1.8pt}
    \renewcommand{\arraystretch}{1.05}

    \begin{adjustbox}{max width=\columnwidth}
    \begin{tabular}{
        @{}
        >{\raggedright\arraybackslash}p{3cm}
        l c c
        *{11}{S[table-format=2.2, detect-weight=true]}
        @{}
    }
        \toprule
        \multirow{2}{*}{\textbf{Codec}}
        & \multirow{2}{*}{\makecell{\textbf{Bit}\\\textbf{rate}}}
        & \multirow{2}{*}{\textbf{$F_s$}}
        & \multirow{2}{*}{\makecell{\textbf{Is}\\\textbf{stereo?}}}
        & \multicolumn{2}{c}{\textbf{Signal}}
        & \multicolumn{1}{c}{\textbf{LPAPS}}
        & \multicolumn{3}{c}{\textbf{FD}}
        & \multicolumn{3}{c}{\textbf{MMD}}
        & \multicolumn{1}{c}{\textbf{MIR}}
        & \multicolumn{1}{c}{\textbf{MUSHRA}} \\
        \cmidrule(lr){5-6}
        \cmidrule(lr){7-7}
        \cmidrule(lr){8-10}
        \cmidrule(lr){11-13}
        \cmidrule(lr){14-14}
        \cmidrule(l){15-15}
        & & & &
        {\textbf{Mel}$\downarrow$}
        & {\textbf{SDR}$\uparrow$}
        & {\textbf{CLAP}$\downarrow$}
        & {\textbf{MERT}$\downarrow$}
        & {\textbf{PaSST}$\downarrow$}
        & {\textbf{CLAP}$\downarrow$}
        & {\textbf{MERT}$\downarrow$}
        & {\textbf{PaSST}$\downarrow$}
        & {\textbf{CLAP}$\downarrow$}
        & {\textbf{Onset F1} \%$\uparrow$}
        & {\textbf{Score}$\uparrow$} \\
        \midrule

        Real Performance Audio & {--} & {--} & \cmark
        & {0.00} & {121} & {0.00}
        & {0.00} & {0.00} & {0.00}
        & {0.00} & {0.00} & {0.00}
        & {98.33} & {84.8} \\

        \midrule
        \multicolumn{15}{@{}l}{\textit{General Neural Codecs}} \\

        EnCodec~\citep{defossez2022encodec}
        & 24kbps & {48 kHz} & \cmark
        & {0.741} & \textbf{11.6} & {1.32}
        & {0.334} & {138} & {0.152}
        & {1.70} & {47.7} & {0.870}
        & {96.43} & {47.6} \\

        DAC~\citep{kumar2023dac}
        & 7.8kbps & {44.1 kHz} & \xmark
        & {0.836} & {5.77} & \textbf{1.15}
        & \textbf{0.124} & {170} & {0.150}
        & \textbf{0.608} & {56.8} & {0.979}
        & \textbf{96.91} & {55.9} \\

        SpectroStream~\citep{li2025spectrostream}
        & 16kbps & {48 kHz} & \cmark
        & \textbf{0.665} & {2.73} & {1.29}
        & {0.276} & \textbf{93.6} & \textbf{0.0668}
        & {1.20} & \textbf{39.7} & \textbf{0.335}
        & {74.94} & {57.0} \\

        \midrule
        \multicolumn{15}{@{}l}{\textit{Piano Neural Codecs}} \\

        MIDI-VALLE Codec~\citep{tang2025midivalle}
        & 2.2kbps & {32 kHz} & \xmark
        & {0.864} & {8.11} & {1.37}
        & {0.224} & {92.6} & {0.111}
        & {1.00} & {38.2} & {0.535}
        & {84.85} & {68.2} \\

        U-MusT DAC~\citep{jung2025umust}
        & 3.4kbps & {44.1 kHz} & \xmark
        & \textbf{0.693} & \textbf{9.65} & {1.29}
        & {0.498} & {92.3} & {0.115}
        & {1.59} & {42.2} & {0.713}
        & \textbf{90.01} & {73.0} \\

        \rowcolor{shallowblue}
        {PianoPoet DAC}
        & 3.2kbps & {48 kHz} & \cmark
        & {0.766} & {8.02} & {1.15}
        & {0.0619} & {50.9} & {0.0553}
        & {0.267} & {24.4} & {0.250}
        & {87.36} & \textbf{79.4} \\

        \quad w/o semantic distill.
        & {} & {} & {}
        & {0.762} & {8.04} & \textbf{1.14}
        & \textbf{0.0532} & \textbf{47.7} & \textbf{0.0525}
        & \textbf{0.228} & \textbf{22.4} & \textbf{0.234}
        & {87.56} & {79.0} \\
        \bottomrule
    \end{tabular}
    \end{adjustbox}
\end{table}

\input{sections/5_1_transcription_ablation}
\subsection{Neural Audio Codec Evaluation}
\label{ssec:ablation_codec}
\input{sections/5_audio_tokenizer_evaluation}

\subsection{Rendering ablations}
\label{ssec:ablation_rendering}
\input{sections/5_2_rendering_ablation}

\subsection{Stereo Control}
\label{ssec:res_qualitative}
\begin{figure*}[t]
    \centering

    \begin{subfigure}[t]{0.57\textwidth}
        \centering
        \vspace{0pt}
        \includegraphics[width=\linewidth]
            {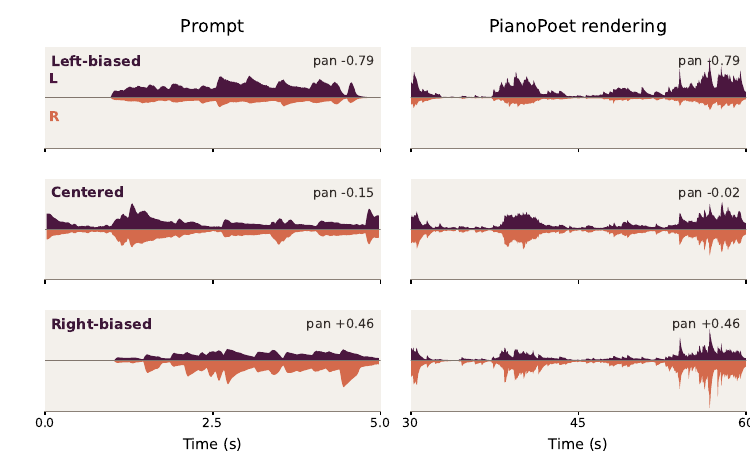}
        \caption{}
        \label{fig:qualitative-envelope}
    \end{subfigure}
    \hfill
    \begin{subfigure}[t]{0.40\textwidth}
        \centering
        \vspace{0pt}
        \includegraphics[width=\linewidth]
            {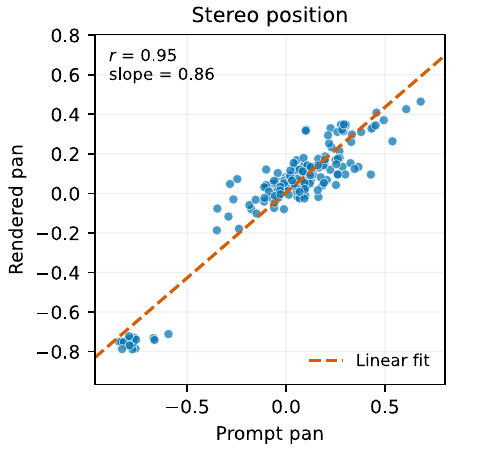}
        \caption{}
        \label{fig:qualitative-scatter}
    \end{subfigure}
    \caption{
        Stereo control through acoustic prompts.
        \textbf{(a)} Left and right channel envelopes for three prompts and
        the corresponding renderings of the same MIDI input.
        \textbf{(b)} Estimated stereo positions of prompts and renderings on the
        MAESTRO test set ($r = 0.95$).
    }
    \label{fig:qualitative}
\end{figure*}

\Cref{fig:qualitative-envelope} shows that PianoPoet follows the stereo
position of the acoustic prompt when rendering the same MIDI input with
different prompts. Across the MAESTRO test set, we observe a strong
correlation between the stereo positions of the prompts and renderings
(\cref{fig:qualitative-scatter}). We estimate stereo position as described
in \cref{app:loudcorr_stereopan}.

\begin{table}[t]
    \centering
    \caption{Piano rendering ablations, evaluated on the MAESTRO v3 test set.
    Best scores are bold.}
    \label{tab:rendering_ablation}
    \scriptsize
    \setlength{\tabcolsep}{2pt}
    \renewcommand{\arraystretch}{1.08}

    \resizebox{\columnwidth}{!}{%
    \begin{tabular}{
        @{}l
        S[table-format=1.3, detect-weight=true]
        S[table-format=3.1, detect-weight=true]
        S[table-format=1.4, detect-weight=true]
        S[table-format=1.3, detect-weight=true]
        S[table-format=2.1, detect-weight=true]
        S[table-format=1.3, detect-weight=true]
        S[table-format=1.2, detect-weight=true]
        S[table-format=2.2, detect-weight=true]
        S[table-format=2.2, detect-weight=true]
        S[table-format=2.2, detect-weight=true]
        S[table-format=1.3, detect-weight=true]
        S[table-format=1.2, detect-weight=true]
        S[table-format=1.3, detect-weight=true]
        @{}
    }
        \toprule
        \textbf{Configuration}
        & \multicolumn{3}{c}{\textbf{FD}$\downarrow$}
        & \multicolumn{3}{c}{\textbf{MMD}$\downarrow$}
        & \multicolumn{1}{c}{\textbf{LPAPS}$\downarrow$}
        & \multicolumn{3}{c}{\textbf{Note-level F1 \%}$\uparrow$}
        & \multicolumn{1}{c}{\textbf{Pedal}$\downarrow$}
        & \multicolumn{1}{c}{\textbf{Mel}$\downarrow$}
        & \multicolumn{1}{c}{\shortstack{\textbf{Log-RMS}\\\textbf{Corr.}}$\uparrow$} \\
        \cmidrule(lr){2-4}
        \cmidrule(lr){5-7}
        \cmidrule(lr){8-8}
        \cmidrule(lr){9-11}
        \cmidrule(lr){12-12}
        \cmidrule(lr){13-13}
        \cmidrule(l){14-14}
        {}
        & \multicolumn{1}{c}{\textbf{MERT}}
        & \multicolumn{1}{c}{\textbf{PaSST}}
        & \multicolumn{1}{c}{\textbf{CLAP}}
        & \multicolumn{1}{c}{\textbf{MERT}}
        & \multicolumn{1}{c}{\textbf{PaSST}}
        & \multicolumn{1}{c}{\textbf{CLAP}}
        & \multicolumn{1}{c}{\textbf{CLAP}}
        & \multicolumn{1}{c}{\textbf{Onset}}
        & \multicolumn{1}{c}{\shortstack{\textbf{Onset,}\\\textbf{Offset}}}
        & \multicolumn{1}{c}{\shortstack{\textbf{Onset, Offset}\\\textbf{\& Velocity}}}
        & {} & {} & {} \\
        \midrule

        Parallel linear heads
        & {0.174} & {68.8} & {0.0625}
        & {0.589} & {32.9} & {0.294}
        & {1.82}
        & {71.71} & {42.44} & {37.97}
        & {0.200} & {1.13} & {0.956} \\

        \quad + Transformer head
        & \textbf{0.110} & {60.5} & {0.0578}
        & \textbf{0.293} & {28.7} & {0.273}
        & {1.85}
        & {60.82} & {34.00} & {30.47}
        & \textbf{0.199} & \textbf{1.11} & \textbf{0.959} \\

        \rowcolor{shallowblue}
        \qquad + Semantic distillation
        & {0.139} & \textbf{59.2} & \textbf{0.0563}
        & {0.464} & \textbf{25.9} & \textbf{0.241}
        & \textbf{1.81}
        & \textbf{73.41} & \textbf{43.44} & \textbf{39.25}
        & {0.200} & {1.15} & {0.954} \\

        \rowcolor{shallowblue}
        PianoPoet (unified)
        & {0.136} & {64.3} & {0.0631}
        & {0.417} & {30.4} & {0.282}
        & {1.83}
        & {70.47} & {40.79} & {36.63}
        & {0.201} & {1.12} & {0.957} \\

        \bottomrule
    \end{tabular}%
    }
\end{table}

\section{Conclusion}
\input{sections/6_conclusion}
\clearpage
\subsubsection*{Acknowledgments}
We thank the P-MUSE team (Chong Jing, Junan Zhang, Jing Yang, Yulun Wu, Fan Fan,
and Zhizheng Wu) and the RenderBox team (Huan Zhang, Akira Maezawa, and Simon
Dixon) for providing inference results and/or discussions.

\subsection*{AI use statement}
We used generative AI tools to proofread the manuscript, correct typographical and grammatical errors, and improve its layout and formatting. 
AI tools were also used to assist with coding tasks such as general debugging, demo-page development, computing environment setup, and other supporting tasks. 
Nevertheless, all experimental designs and scientific content were developed by the authors. We reviewed and revised all AI-assisted material and take full responsibility for the scientific claims, reported results, text, and artifacts in the final submission.

\subsection*{Reproducibility statement}
\Cref{sec:method_pianopoet} describes the unified autoregressive formulation,
sequence construction, training objective, and task-specific audio
representations. \Cref{app:midi_tokenizer} details MIDI tokenization and
full-track reconstruction, and \cref{app:semantic_audio_frames} describes the
semantic audio features.
\Cref{app:transformer_config} reports the configurations and parameter counts of the transformer and conformer modules.
\Cref{ssec:exp_data} documents the training and evaluation datasets, while \cref{ssec:metrics} and \cref{app:loudcorr_stereopan} define the evaluation metrics.
\Cref{ssec:exp_setup} describes the two-stage codec training procedure and the training and checkpoint selection of the single-task and joint models. \Cref{app:data_aug} specifies the waveform-augmentation pipeline.
We will release the source code, including the codec training and inference code, along with model configurations, preprocessing and evaluation pipelines, and other supporting materials to facilitate reproduction of our results.

\bibliography{references}
\bibliographystyle{iclr2027_conference}

\newpage
\appendix
\crefalias{section}{appendix}
\crefalias{subsection}{appendix}

\section{MIDI Tokenization and Crop Boundaries}
\label{app:midi_tokenizer}
We use the \texttt{AbsoluteTokenizer} from \texttt{aria-utils}~\citep{bradshaw2025scalingselfsupervisedrepresentationlearning}.\footnote{\urlstyle{same}\url{https://github.com/EleutherAI/aria-utils}.}
We restrict the instrument vocabulary to piano, disable drum tokens, and omit
composer, form, and genre prefixes. We reduce the velocity quantization step
from 10 to 5 and enable sustain pedal tokens.

To construct a MIDI crop for training or rendering, we retain notes whose
recorded intervals overlap the crop. We set the onset of notes that begin
before the crop to time zero and truncate notes that extend past its end.
We preserve leading silence to keep the MIDI and audio aligned. If the sustain
pedal is already down at the start of a crop and affects a note in the crop,
we represent it as down at time zero. Notes released under sustain can continue
until the pedal is released or the crop ends.

During full-track transcription, we carry notes that cross a window boundary
into the next MIDI prompt at time zero with their remaining durations.
If the pedal is down at the boundary, we prepend a pedal-on event at time zero.
We append only newly generated tokens to the full-track sequence, preserving
the original onsets of carried notes.

\begin{figure}[ht]
    \centering
    \includegraphics[width=0.98\linewidth]{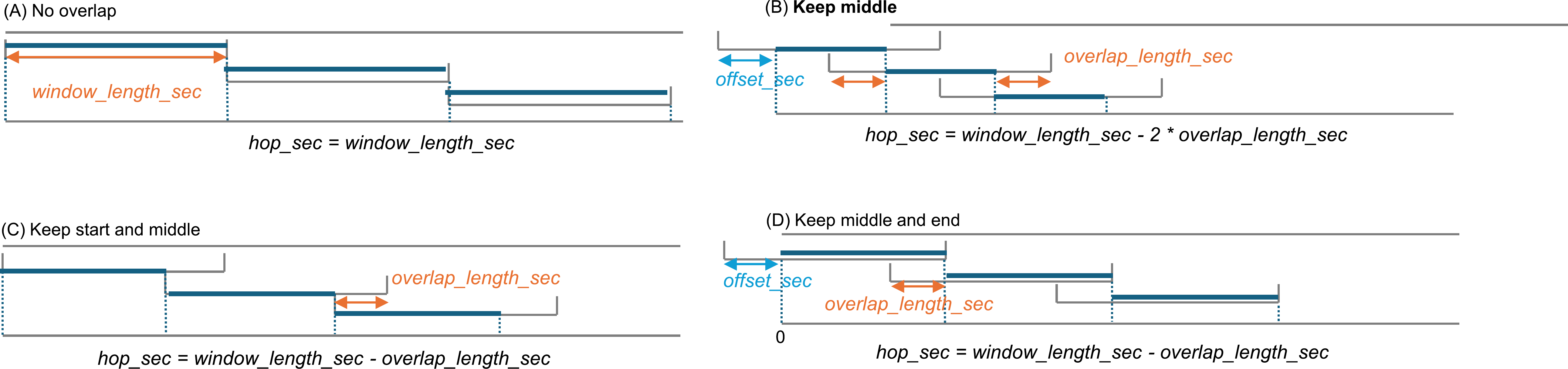}
    \caption{Illustration of different overlap-keep strategies.}
    \label{fig:overlap_keep}
\end{figure}

\textbf{Window overlap.} We compare four ways of reconstructing full-track
MIDI from 15-second windows (\cref{fig:overlap_keep}). Keeping the middle
5~s gives the highest $F_1$ scores that include note offsets, increasing
onset-offset-velocity $F_1$ from 95.92\% without overlap to 99.61\%
(\cref{tab:chunk_overlap_ablation}).

\begin{table}[ht]
    \centering
    \caption{Comparison of chunk overlap-keep configurations.
    Higher $F_1$ percentages are better. Bold indicates the best results.}
    \label{tab:chunk_overlap_ablation}
    \small
    \setlength{\tabcolsep}{7pt}
    \begin{tabular}{
        l
        S[table-format=2.2, detect-weight=true]
        S[table-format=2.2, detect-weight=true]
        S[table-format=2.2, detect-weight=true]
    }
        \toprule
        \textbf{Chunk configuration}
        & {\textbf{Onset $F_1$}}
        & {\textbf{Onset \& offset $F_1$}}
        & {\textbf{Onset, offset \& velocity $F_1$}} \\
        \midrule
        No overlap
        & 98.38 & 95.97 & 95.92 \\
        Keep start and middle
        & 97.62 & 97.32 & 97.27 \\
        Keep middle and end
        & \textbf{99.95} & 96.02 & 95.98 \\
        \textbf{Keep middle (ours)}
        & \textbf{99.95}
        & \textbf{99.64}
        & \textbf{99.61} \\
        \bottomrule
    \end{tabular}
\end{table}

\section{Transcription Audio Features}
\label{app:semantic_audio_frames}

\textbf{Stacked log-mel features.} We compute two mel-spectrograms from audio
sampled at \SI{16}{\kilo\hertz} with a hop of 160 samples. The first uses an
800-sample Hann window and 128 mel bins spanning \SIrange{30}{4000}{\hertz}.
The second uses a 2048-sample Hann window and 384 mel bins spanning
\SIrange{30}{8000}{\hertz}. We concatenate the spectrograms along the frequency
axis to obtain 512-dimensional features at \SI{100}{\hertz}. We floor the mel
power at $10^{-10}$ before taking its base-10 logarithm, floor the log values at
8 units (80~dB) below each input's peak, and map each resulting value $x$ to
$(x+4)/4$.

\textbf{Conformer encoder.} A Whisper-inspired frontend~\citep{radford2022robustspeechrecognitionlargescale}
uses two convolutions, with stride 2 in the second, to reduce the frame rate to
\SI{50}{\hertz} before the conformer. We pretrain the encoder for transcription
with a four-layer, 512-dimensional autoregressive decoder. 
The encoder was pretrained for 200 epochs on the dataset described in \Cref{ssec:exp_data}.
In PianoPoet, we
linearly project the 512-dimensional conformer outputs to the 768-dimensional
input space of the backbone. We train this projection with the backbone when
the conformer is frozen.

\textbf{Mel input ablation.} The mel-input variant uses the same
stacked log-mel features and two-convolution downsampling design. The stem
maps the features directly to the backbone width.

\section{Model Configurations}
\label{app:transformer_config}

\textbf{Shared autoregressive transformer.} Each block uses causal multi-head
self-attention with rotary position embeddings and a SwiGLU feed-forward
network~\citep{shazeer2020glu-transformer}. We apply layer normalization
before each sublayer.

\textbf{Conformer audio encoder.} We add fixed sinusoidal position embeddings
before the conformer stack. In each block, bidirectional self-attention and
a convolution module sit between two half-step feed-forward sublayers.
The convolution module uses a depthwise convolution with a kernel size of 15
and group normalization.

\begin{table}[ht]
\centering
\caption{Architecture and parameter counts of the main PianoPoet components.
The backbone count covers the transformer blocks and final normalization.
The conformer count includes the convolutional stem. The rendering count
covers the full depth transformer head.}
\label{tab:transformer_config}
\resizebox{\columnwidth}{!}{%
\begin{tabular}{lrrrrr}
\toprule
Component                    & Blocks & Hidden width & Heads & FFN width & Parameters \\
\midrule
Shared AR backbone           & 12 & 768 & 12 & 3072 & 113 M \\
Conformer audio encoder      &  4 & 512 &  8 & 2048 &  26 M \\
Rendering depth transformer  &  1 & 512 &  8 & 2048 & 4.7 M \\
\bottomrule
\end{tabular}%
}
\end{table}

\textbf{Codec post-training.} We use a 1,000-step warmup followed by cosine
annealing from $2\times10^{-5}$ to $10^{-5}$. We weight the cosine similarity,
mel, and adversarial losses by 0.1, 15, and 1, respectively.

\section{Audio Evaluation Details}
\label{app:loudcorr_stereopan}

We compute FD, MMD, and LPAPS with the
\href{https://github.com/ik4sumii/audio-eval-tools}{Audio Eval toolbox}%
~\citep{cui2026flomssgenerativemusicsource}.

\paragraph{Log-RMS envelope correlation (Log-RMS Corr.).}
We resample the signals to 24~kHz and truncate them to their common duration.
We use 400~ms frames (9600 samples) with 75\% overlap. For each frame
$\mathbf{x}_t$, we compute the log RMS amplitude
\begin{equation}
    l_t = \log \sqrt{\operatorname{mean}\left(\mathbf{x}_t^2\right)}.
\end{equation}
We discard frames below a threshold set 60~dB below the maximum reference RMS.
We report the Pearson correlation between the reference and estimated log-RMS
envelopes over the retained frames.

\paragraph{Stereo position.}
We duplicate mono recordings across channels. For each channel, we compute
an STFT at 24~kHz using a Hann window, a 2048-point FFT, and a hop of
480 samples (20~ms), then project the power spectrum onto 64 mel bands.
Let $P_{L,i}$ and $P_{R,i}$ be the left and right mel-band powers in
time--frequency bin $i$. We estimate pan as
\begin{equation}
    p_i =
    \frac{P_{R,i}-P_{L,i}}
         {P_{R,i}+P_{L,i}}.
\end{equation}
For bins with nonzero total power, the pan estimate ranges from $-1$ for
fully left-panned audio to $+1$ for fully right-panned audio, with $0$
indicating equal power in the two channels.

\section{Waveform Augmentation for Transcription}
\label{app:data_aug}
During transcription training, we apply waveform augmentation to an entire
batch with probability $0.75$. Conditional on this outer gate, the effects in
\cref{tab:waveform_augmentation} are sampled independently and may be
composed in the order shown. These perturbations do not modify the MIDI target.

\begin{table}[ht]
    \centering
    \caption{Waveform augmentation used for transcription. Probabilities are
    conditional on applying augmentation to the batch.}
    \label{tab:waveform_augmentation}
    \small
    \setlength{\tabcolsep}{4pt}
    \begin{tabular}{@{}l c >{\raggedright\arraybackslash}p{0.62\linewidth}@{}}
        \toprule
        \textbf{Effect} & \textbf{Probability} & \textbf{Sampled parameters} \\
        \midrule
        Fine pitch shift & 0.02 & Shift in $[-15,15]$ cents \\
        Overdrive & 0.05 & Gain \SIrange{0}{25}{\decibel} and color $5$--$95$ \\
        Reverb & 0.75 & Random impulse response; wet mix $0$--$100\%$ \\
        Background noise & 0.75 & Random recording; SNR \SIrange{20}{50}{\decibel} \\
        Filtering & 0.50 & High-pass \SIrange{20}{400}{\hertz}; low-pass
        \SIrange{3.5}{8}{\kilo\hertz}; one or two EQ bands with gain
        $[-6,6]$~dB and $Q\in[0.5,1.5]$ \\
        Hard clipping & 0.05 & Additional gain \SIrange{3}{12}{\decibel} before clipping \\
        \bottomrule
    \end{tabular}
\end{table}

We use TorchAudio\footnote{\urlstyle{same}\url{https://github.com/pytorch/audio}.}
for duration-preserving pitch shifts (phase vocoder and resampling) and
SoX-style overdrive (soft clipping with adjustable even harmonics). For hard
clipping, we apply the sampled gain and clamp samples to $[-1,1]$.

The effect settings and selected reverb or noise recording are shared across
the batch, while reverb wet mix and noise SNR are sampled separately for each
example. Both asset pools were sourced from \href{https://freesound.org/}{Freesound}
and will be released with their license and attribution metadata.
All waveform augmentation is disabled during validation.

\end{document}

%% file: math_commands.tex
\usepackage{amsmath,amsfonts,bm}

\def\eqref#1{equation~\ref{#1}}

\def\1{\bm{1}}

\DeclareMathAlphabet{\mathsfit}{\encodingdefault}{\sfdefault}{m}{sl}
\SetMathAlphabet{\mathsfit}{bold}{\encodingdefault}{\sfdefault}{bx}{n}



%% file: sections/0_abstract.tex
Piano transcription and rendering connect the acoustic and symbolic domains of music in opposite directions, but models that unify these tasks have historically lagged behind task-specific methods.
One approach to unified modeling is
to formulate both tasks as inverse sequence-to-sequence problems that share a
token representation space; however, audio input and output formats appropriate for each task
differ significantly. In this paper, we investigate this challenge and present PianoPoet, a single-checkpoint autoregressive framework that unifies both tasks with a shared transformer backbone. PianoPoet shares a common MIDI tokenizer for both directions while decoupling audio representations: continuous semantic audio frames for fine-grained transcription 
and discrete acoustic tokens from a piano-specific codec for realistic piano rendering.
PianoPoet outperforms prior unified models, achieves the best results among the evaluated generative transcription methods, and outperforms specialized rendering methods on most evaluated metrics. 
It supports full-band stereo rendering, as well as acoustic style and stereo-position control through acoustic conditioning. 
Ablations show that the proposed framework allows both directions to share a common backbone while maintaining performance comparable to its single-task variants.
\ificlrfinal
Available: {\urlstyle{same}\url{https://zzaudio.github.io/pianopoet-demopage/}}.
\fi

%% file: sections/1_intro.tex
Solo-piano transcription and rendering provide a challenging setting for studying the connection between the acoustic and symbolic domains of music.
Piano transcription must recover overlapping notes, timing, and dynamics from audio at a very fine temporal resolution~\citep{benetos2019amt-overview}, 
whereas piano rendering aims to transform symbolic events into natural performance audio which is acoustically realistic. 
Although pianists handle both tasks bidirectionally,  unified models \citep{jung2025umust} lag behind task-specific methods \citep{hawthorne2021mt3piano, tang2025midivalle}.

A primary challenge in unifying these tasks into one model lies in the differences in both the audio representations and technical paradigms best suited to each application.
Piano transcription is dominated by discriminative models that predict frame-level pitch activations or directly score note events~\citep{hawthorne2017onset-and-frame,kong2021pianotranscription,
toyama2023hft, yan2024transkun}.
Autoregressive (AR) transcription models generate sequences of MIDI-like tokens~\citep{hawthorne2021mt3piano,gardner2021mt3, rouard2026muscriptor} and remain behind discriminative methods on transcription accuracy benchmarks.
Piano rendering models perform the opposite role: predicting audio conditioned on MIDI~\citep{midi1996} events.
This has been done with a variety of generative frameworks, including GANs~\citep{dong2022deepperformer}, diffusion models~\citep{jing2026pmuse}, and acoustic-token models~\citep{tang2025midivalle, jung2025umust}.
These approaches reflect different representational requirements: transcription benefits from fine-grained audio detail, whereas rendering benefits from compact representations that preserve perceptual quality.

Despite these differences, efforts have been made to unify both directions into
one framework. Wave2MIDI2Wave~\citep{hawthorne2018Wave2Midi2Wave} used two
models with distinct architectures for transcription and rendering, both
trained on the MAESTRO dataset. More recently, U-MusT~\citep{jung2025umust}
handled both tasks with a unified transformer-based architecture
\citep{raffel2020T5}, shared audio and MIDI representations, and a similar
next-token-prediction objective for each direction. However, it still used a
separate checkpoint for each task and remained substantially behind the
state-of-the-art (SOTA) for task-specific methods.

\begin{figure}[t]
    \centering
    \includegraphics[width=0.95\linewidth]{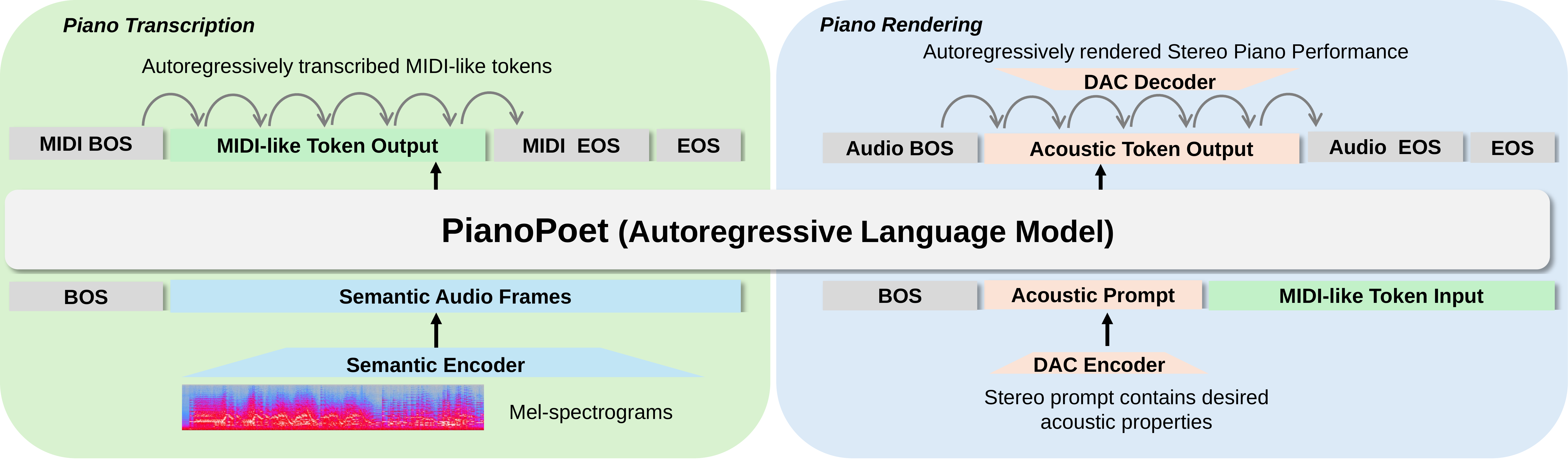}
    \caption{PianoPoet uses a shared autoregressive model for piano transcription
    (left) and rendering (right). For transcription, a pretrained conformer-based \citep{gulati2020conformer}
    encoder produces semantic audio frames, which are embedded into the model's
    latent space. The model then predicts MIDI-like tokens autoregressively.
    For rendering, MIDI-like tokens prompt the model to predict acoustic tokens
    autoregressively. A neural audio codec
    trained for realistic piano reconstruction decodes these tokens into audio.
    An optional acoustic prompt conditions rendering.}
    \label{fig:model}
\end{figure}

In this work, we introduce \textit{PianoPoet}, a single-checkpoint model that
unifies piano transcription and rendering in an autoregressive framework
(\cref{fig:model}). As the divergent technical approaches to each task
complicate unification, we formulate both as sequence-to-sequence problems,
allowing them to be handled by a shared causal transformer backbone
\citep{radford2019gpt2}. We identify the construction of training sequences
with task-specific representations as a key ingredient for unification, and
address this challenge by sharing a MIDI tokenizer whilst decoupling audio
representations: continuous semantic audio frames for fine-grained
understanding and discrete acoustic tokens from a piano-specific codec for realistic
rendering (\cref{fig:model}). This design allows both tasks to be
optimized under a common autoregressive next-token-prediction objective while
preserving fine-grained information retrieval and acoustically natural
rendering.

On MAESTRO \citep{hawthorne2018Wave2Midi2Wave}, PianoPoet achieves the highest scores among the evaluated
autoregressive transcription models on all three note-level $F_1$ metrics.
Its onset $F_1$ of 97.94\% is within 0.42 percentage points of the best
discriminative model. In the transcription ablation without waveform
augmentation, using acoustic tokens as input reduces onset $F_1$ from 96.87\%
with mel inputs to 75.96\%, even with semantic distillation. PianoPoet performs
comparably to the task-specific transcription variant using the same audio
encoder, with differences of at most 0.07 $F_1$ points on MAESTRO. For
rendering, PianoPoet achieves the best distribution matching, perceptual
similarity, mel distance, and log-RMS correlation among the evaluated
baselines. It also receives the highest subjective rating, scoring 4.15 out
of 5 compared with 2.59 for the highest-rated baseline.

In summary, our contributions are as follows:

\begin{enumerate}
    \item We present PianoPoet, a single-checkpoint autoregressive model which
    unifies piano transcription and rendering capabilities, achieving competitive
    performance in both tasks.
    \item Through ablation studies, we show that PianoPoet performs
    comparably to single-task variants. This indicates little interference
    between the two tasks when decoupled audio representations are used and
    suggests that this framework could be extended to additional tasks.
    \item We conduct studies to investigate the impact of audio representations
    on transcription and rendering, offering practical
    insights into the development of task-specific models. We find that while
    the piano-specific full-band stereo codec enables realistic piano
    rendering, the resulting acoustic tokens are not appropriate for
    transcription.
\end{enumerate}

%% file: sections/3_0_method.tex
PianoPoet jointly models piano transcription and rendering within a single autoregressive transformer without cross-attention. We formulate these as inverse sequence-to-sequence tasks that share a transformer embedding space and MIDI tokenizer (\Cref{ssec:midi-tokenizer}).
We base the shared transformer backbone on the Llama 3 architecture~\citep{llamateam2024llama3}, however we opt for standard layer norm and multi-head attention instead of RMS norm and group-query attention, respectively (\Cref{app:transformer_config}).

For transcription, we produce input audio representations using a frozen conformer based mel-spectrogram encoder (\Cref{ssec:method_pianopoet_trans}). For rendering, we represent audio input and training targets as acoustic tokens generated using a solo-piano specific audio codec (\Cref{ssec:piano-dac}), and predict the acoustic tokens using a depth transformer (\Cref{ssec:method_pianopoet_render}).

To construct training examples, we select 15-second crops from temporally aligned audio and MIDI training data, optionally apply task-specific data augmentation (e.g., pitch-shifting for rendering and audio degradations for transcription), and concatenate the MIDI and audio representations. \Cref{fig:model} illustrates this sequence construction. In this section, we provide an overview of the individual components and describe how the different audio representations are incorporated into the model, along with the associated prediction objectives.
\iclrspace{-1mm}
\subsection{MIDI Tokenization}
\label{ssec:midi-tokenizer}
\begin{figure}[t]
    \centering
    \includegraphics[width=0.98\linewidth]{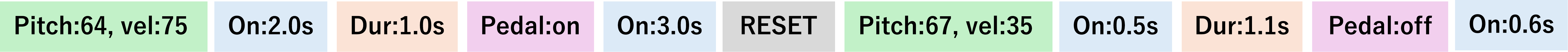}
    \caption{Example MIDI token sequence. The \texttt{Pedal:on} message marks a
    sustain pedal press at 3.0~s. \texttt{RESET} advances the time origin by 5~s,
    so the next note begins at 5.5~s and \texttt{Pedal:off} marks the release at
    5.6~s. See \cref{app:midi_tokenizer} for details
    on the tokenizer and full-track reconstruction.}
    \label{fig:midi-sequence}
\end{figure}

\iclrspace{-1mm}
We use the tokenizer of \citet{bradshaw2025scalingselfsupervisedrepresentationlearning} to convert MIDI events into sequences of discrete tokens.
Each note is encoded using a joint pitch-velocity token, followed by an onset token and a duration token.
The joint pitch-velocity vocabulary consists of $128 \times 26 = 3,328$ combinations, covering 128 MIDI pitches and 26 quantized velocity levels. Both onset times and durations are quantized at a resolution of 10~ms, and durations are capped at 5000~ms. The tokenizer uses a hybrid absolute-relative scheme for onsets, where timestamps are encoded within 5-second windows and a reset token is introduced when the timestamp exceeds 5~s. The sustain pedal is represented using pedal-on and pedal-off tokens.
\Cref{fig:midi-sequence} visualizes an example of MIDI tokenization. Further details of the tokenization scheme are provided in \cref{app:midi_tokenizer}.

%% file: sections/3_1_method.tex
Audio encoders have been shown to be beneficial for music transcription tasks
\citep{liao2024sonido, yeung2026noise2note, chaturvedi2026AMTChallenge2025,
rouard2026muscriptor}. To explore this, we pretrained a conformer-based audio
encoder \citep{gulati2020conformer} that processes mel-spectrograms into
continuous audio features at 50~Hz that we embed into the decoder's input
space. 
We first train a transcription-only model from scratch, jointly optimizing the
conformer encoder and a smaller autoregressive decoder. This stage uses the
same audio-to-MIDI objective as PianoPoet's transcription task. We then use the
resulting encoder as a frozen feature extractor when training the unified
PianoPoet model.
Further details of the conformer configuration are provided in
\Cref{app:semantic_audio_frames}.

In our ablations, we investigate two alternative audio representations for
piano transcription: \textbf{Acoustic tokens.} We use the same acoustic tokens
as for piano rendering. This simplifies the overall architecture. However,
these tokens have a constant, typically low, information rate and are optimized for
perceptual reconstruction rather than the preservation of fine-grained pitch and timing
information. \textbf{Mel input.} We use a minimal convolutional stem
to embed normalized mel-spectrograms into the transformer's input space. This
design encourages the transformer backbone to learn semantic extraction
directly from the spectrograms. In the transcription ablation, we also compare
keeping the pretrained conformer frozen with finetuning it alongside the
PianoPoet backbone. The experimental configurations for these ablations are
described in \cref{ssec:exp_setup}.

%% file: sections/4_1_datasets.tex
We use the MAESTRO v3 training split as the basis of the training data for both
tasks \citep{hawthorne2018Wave2Midi2Wave}. For transcription, we supplement
MAESTRO with 590 hours of paired audio and MIDI, synthesized from the \texttt{unique} subset of the Aria-MIDI dataset \citep{bradshaw2025ariamidi}.
This follows prior work showing that synthetic training data
can improve transcription performance
\citep{kusaka2025virtual-guitar-amt,rouard2026muscriptor}. We use the combined
MAESTRO and synthetic data to train the conformer encoder transcription
model. To isolate the effect of synthetic data, we also train MAESTRO-only
variants of both. For rendering, we supplement MAESTRO with a subset of ATEPP
\citep{zhang2022atepp}, following M2A and MIDI-VALLE
\citep{tang2025m2a,tang2025midivalle}. We train the joint model on all three
datasets, using MAESTRO examples for both tasks, synthetic Aria-MIDI examples
only for transcription, and ATEPP examples only for rendering. 

We evaluate both tasks on the official MAESTRO v3 test split. Following
\citet{yan2024transkun}, we also evaluate transcription on the
ENSTDkAm/MUS and ENSTDkCl/MUS subsets of MAPS~\citep{maps}.

%% file: sections/4_2_setup.tex
\textbf{PianoPoet DAC training.} We pretrain the codec for 1 million steps with
a global batch size of 24. We use a learning rate of $10^{-4}$ with a
10,000-step linear warmup followed by cosine annealing toward $10^{-6}$. We
start with 0.64-second audio crops and increase the crop length to 1.28~s
after 600,000 steps. After pretraining, we add a cosine similarity loss between
the codec's pre-quantization embeddings and the pretrained conformer's
features, computed on the same 15-second audio crops
(\Cref{ssec:piano-dac} and \Cref{app:transformer_config}). We continue to use 1.28-second
crops for waveform reconstruction. We use a global batch size of 10 for
post-training and stop after 200,000 steps.

\textbf{Single-task and unified model training.} The single-task transcription
and rendering variants, as well as the unified PianoPoet model, all use the
autoregressive transformer architecture described in
\Cref{sec:method_pianopoet}. The backbone and conformer-based audio encoder
have 113M and 26M parameters, respectively. See \cref{app:transformer_config}
for more information on their configurations. We initialize the conformer with
weights pretrained for transcription as described in
\Cref{ssec:method_pianopoet_trans} and keep it frozen except in the finetuning
ablation.

For each recording, we set crop start times at 10-second intervals. In each
epoch, we shift each start time by a random offset between $-5$~s and $+5$~s,
using the same offset for the audio and MIDI. For every training example, we
sample a pitch shift uniformly from $-2$ to $+2$ semitones and
apply it to both the audio and MIDI. For transcription, we then apply waveform
degradation with probability 75\% per mini-batch, using random EQ, noise,
convolutional reverb, and distortion. We skip waveform degradation in the
acoustic-token input ablation because the tokens are precomputed offline due to
computational constraints. To isolate the effect of waveform degradation, we
also train a mel-input model without it. Further details on the waveform
degradation pipeline can be found in \Cref{app:data_aug}.

We train the single-task variants and the unified PianoPoet model for 180,000 steps
using AdamW \citep{loshchilov2017adamw} with a peak learning rate of
$2\times10^{-4}$, betas of $(0.9, 0.95)$, and weight decay of $10^{-3}$.
We use a global batch size of 128 and a maximum
sequence length of 3,072 tokens. For unified training, we sample rendering and
transcription examples in a 3:1 ratio. The learning rate increases linearly over
the first 2,000 steps and then decays linearly to 10\% of its peak. At the end of
each epoch, we evaluate on the MAESTRO v3 validation split and select the
checkpoint with the lowest validation loss. For the joint model, we average the
transcription and rendering validation losses for checkpoint selection.

%% file: sections/4_3_inference_and_metrics.tex
\iclrspace{-1mm}
\subsection{Inference and Evaluation Metrics}
\label{ssec:metrics}
\iclrspace{-1mm}
PianoPoet transcribes and renders full tracks using overlapping 15-second
windows with a 5-second stride. In each interior window, we reuse the MIDI or
acoustic tokens already generated for its first 5~s and generate the next
5~s. We join the generated segments to reconstruct each track, decoding
acoustic tokens (sampled at temperature 1.05) to audio for rendering. In the
rendering benchmark, P-MUSE and
PianoPoet use the first five seconds of the corresponding ground truth recording as an audio
prompt. For MIDI-VALLE's three-second paired prompt, we use the audio and
aligned MIDI from the last three seconds of the same excerpt.

For transcription, we compare each full-track MIDI transcription with
its reference MIDI and report note-level onset, onset-offset, and
onset-offset-velocity $F_1$ scores computed using
\texttt{mir\_eval}~\citep{raffel2014mireval}\footnote{\urlstyle{same}\url{https://github.com/mir-evaluation/mir_eval}.}
with its default matching tolerances. For rendering, we use Transkun
\citep{yan2024transkun}, a state-of-the-art piano transcription model, to
transcribe rendered audio and compute the same three scores against the ground
truth. We also report the following rendering metrics:

\textbf{Distribution matching.} These metrics measure the overall distance
between sets of embeddings extracted from ground-truth and rendered audio. We
extract embeddings using MERT-24kHz~\citep{li2024mert},
PaSST-32kHz~\citep{koutini2021passt}, and
CLAP-48kHz~\citep{wu2023clap}\footnote{\fontencoding{T1}\selectfont\urlstyle{same}We
use the
\href{https://huggingface.co/lukewys/laion_clap/blob/main/music_audioset_epoch_15_esc_90.14.pt}{\nolinkurl{music_audioset_epoch_15_esc_90.14.pt}}
checkpoint.} and compare the embedding distributions using Fr\'echet distance
(FD)~\citep{kilgour2018fad} and maximum mean discrepancy
(MMD)~\citep{mmd-paper}. We compute all embeddings on non-overlapping 10-second
clips from the full tracks.

\textbf{Perceptual distance.} We use learned perceptual audio patch similarity
(LPAPS)~\citep{iashin2021specvqgan, saito2025soundctm} to measure the pairwise
distance between CLAP embeddings of corresponding rendered and reference audio.

\textbf{Signal-based metrics.} For codec reconstruction, we use mel
spectrogram distance as in DAC~\citep{kumar2023dac} and SDR as implemented
in MDX23~\citep{fabbro2024mdx}. For piano rendering, we follow
MIDI-VALLE~\citep{tang2025midivalle} and report mel distance to the reference
audio. We also report log-RMS envelope correlation to measure
how closely the rendered performance follows the dynamics of the reference.
\Cref{app:loudcorr_stereopan} describes how we compute this correlation.

\textbf{Pedal distance.} To assess how well the rendering reproduces the
acoustic effects of sustain pedaling, we estimate a pedal-depth curve from
the rendered audio~\citep{zhang2026pedal}. We report the $L_1$ distance
between this estimate and the reference curve derived from the sustain pedal
events in the input MIDI.

\textbf{Listening Tests.} For codec reconstruction, we report MUSHRA
scores on a 0-100 scale to measure perceived reconstruction quality. For
piano rendering, we report five-point ratings of overall naturalness.
Listeners with varying levels of musical experience rated the renderings,
and the original human performance was included among the rated samples
as a hidden reference. The listening material was drawn from tracks by
10 composers spanning the 18th to 20th centuries.

%% file: sections/5_0_comparison.tex
We compare our unified PianoPoet checkpoint with task-specific baselines for
piano transcription (\cref{tab:piano_transcription_benchmark}) and rendering
(\cref{tab:rendering_main}).

\textbf{Transcription.} The unified PianoPoet checkpoint achieves the highest
scores among the evaluated generative models on all three note-level $F_1$
metrics on MAESTRO. Among the discriminative baselines, SFT-CRNN leads on
onset $F_1$, and Transkun leads on both offset-sensitive metrics. Without finetuning
on MAPS, PianoPoet achieves 89.70\% onset $F_1$, ranking second among the
models in the table. We interpret the offset-sensitive MAPS scores with
caution given documented note-offset alignment errors in the Disklavier
subsets~\citep{yan2024transkun}.

\textbf{Rendering.} PianoPoet achieves the best
distribution matching (FD and MMD), perceptual similarity (LPAPS), and
signal-based scores (mel distance and log-RMS correlation) among the evaluated
piano rendering techniques. In the listening test, PianoPoet scores 4.15 out of 5, compared with 2.59 for MIDI-VALLE, the highest-rated baseline,
and 4.55 for the real recordings.

With the default \texttt{mir\_eval} settings (50~ms onset tolerance), PianoPoet
renderings score 70.47 on onset $F_1$, compared with 81.19 for MIDI-VALLE and
90.84 for P-MUSE. For onset-offset $F_1$, PianoPoet scores 40.79, ahead of
MIDI-VALLE (33.79) and P-MUSE (32.45). FluidSynth, a virtual instrument,
achieves the highest onset and onset-offset $F_1$ of 98.71 and 90.28,
respectively. To investigate sensitivity to \texttt{mir\_eval} settings, we
re-calculated the note-level rendering metrics in \Cref{tab:rendering_main}
with increased onset and offset tolerances of 100~ms. This raises PianoPoet's
onset/onset-offset $F_1$ scores to 81.06/57.08 (respectively), compared with
82.11/41.38 for MIDI-VALLE and 90.97/40.32 for P-MUSE. PianoPoet's larger gain
in onset $F_1$ suggests that timing deviations contribute to its lower score at
50~ms tolerance. The low-bitrate audio codecs used by PianoPoet and MIDI-VALLE
could contribute to their remaining gap in onset $F_1$ relative to P-MUSE,
which generates mel-spectrograms directly.

%% file: sections/5_1_transcription_ablation.tex
\Cref{tab:input_feature_ablation} shows the results from our ablation on the
effect of audio input representations on piano transcription performance.
Compared to the mel variant without waveform augmentation, using acoustic
tokens from our neural audio codec as inputs for transcription results in
substantially lower scores. Conversely, the conformer-based semantic encoder
outperforms the mel baselines on MAESTRO and in onset $F_1$ on MAPS, with
frozen and finetuned variants performing similarly. Including waveform
augmentation improves onset $F_1$ scores on the MAPS dataset, which evaluates
out-of-distribution generalization. Finally, our unified checkpoint, PianoPoet,
performs similarly to the transcription-only variant with the frozen conformer,
suggesting that unification has little effect on transcription performance in
this setup.

%% file: sections/5_audio_tokenizer_evaluation.tex
\Cref{tab:codec_quality} compares the reconstruction quality of PianoPoet DAC
with that of general-purpose and piano-specific codecs. Among the general-purpose
codecs, SpectroStream achieves the lowest mel distance, EnCodec achieves the
highest SDR, and DAC and EnCodec achieve the highest onset $F_1$ scores. At
3.2~kbps, PianoPoet DAC
achieves lower FD and MMD than all baseline codecs,
while remaining competitive on the signal metrics and matching the best
baseline LPAPS score. Its onset $F_1$ of 87.36 exceeds that of the MIDI-VALLE
codec and trails EnCodec and DAC. PianoPoet DAC also receives the highest
MUSHRA score among the evaluated codecs (79.4). Semantic distillation 
had little change in metrics.
We evaluate its effect on downstream rendering in
\Cref{ssec:ablation_rendering}.

%% file: sections/5_2_rendering_ablation.tex
\Cref{tab:rendering_ablation} shows the results from our ablation on design
choices for piano rendering. The parallel linear head provides a strong
baseline. Replacing it with a single-layer depth transformer improves FD and
MMD metrics across the board, at the cost of worse note-level $F_1$ scores.
When repeating this experiment with the version of PianoPoet DAC with semantic
distillation, the resulting model has improved note-level scores while
maintaining the competitiveness in other metrics. As in the transcription
ablation, the unified PianoPoet model performs similarly to its task-specific
counterpart, suggesting that joint training has little effect on either task in
this setup.

%% file: sections/6_conclusion.tex
In this work, we introduce PianoPoet, a single-checkpoint autoregressive model
that unifies piano transcription and rendering with a shared transformer
backbone and MIDI tokenizer. When evaluated on MAESTRO, PianoPoet achieves the
best transcription results among the generative methods we evaluate and is
competitive with discriminative approaches. For rendering, PianoPoet
outperforms the evaluated baselines on most metrics and supports full-band
stereo rendering with control over stereo position through acoustic prompts.

Our ablations show that the same acoustic tokens that support realistic piano
rendering yield substantially lower transcription accuracy than mel inputs,
even with semantic distillation. By using features from a pretrained conformer
for transcription and keeping acoustic tokens for rendering, we substantially
improve transcription accuracy and can train a single model that performs
comparably to the single-task variants on both tasks. Future work could test
whether this approach extends to other music understanding and editing
tasks, such as answering questions about music recordings and rendering
multiple instruments.